\documentclass[11pt,letterpaper]{article}
\usepackage[T1]{fontenc}
\usepackage{lmodern}
\usepackage[margin=1in]{geometry}
\usepackage{mathtools,amssymb,amsthm,booktabs,graphicx,microtype}
\usepackage[authoryear,round]{natbib}
\usepackage{xurl,placeins}
\usepackage[hidelinks]{hyperref}
\hypersetup{pdftitle={When Do Unlabeled States Improve Markov Prediction?},
  pdfauthor={Xinyu Chen and Yiming Ma},pdfsubject={Markov prediction}}
\newtheorem{theorem}{Theorem}
\newtheorem{corollary}[theorem]{Corollary}
\newtheorem{lemma}[theorem]{Lemma}
\newenvironment{keywords}{\par\smallskip\noindent\textbf{Keywords.} }{\par}
\newcommand{\E}{\mathbb E}
\newcommand{\Prob}{\mathbb P}
\newcommand{\Ber}{\operatorname{Bern}}
\newcommand{\Var}{\operatorname{Var}}
\newcommand{\Cov}{\operatorname{Cov}}
\newcommand{\one}{\mathbf 1}
\newcommand{\R}{\mathcal R}
\newcommand{\uniform}{\operatorname{Unif}}
\newcommand{\hbin}{h_{\mathrm{b}}}
\newcommand{\Mcal}{\mathcal M}

\newcommand{\AIdisclosure}{OpenAI Codex assisted with mathematical derivations, software development, computational checks, and manuscript preparation. The authors are responsible for the final content.}

\newcommand{\beforereferences}{\FloatBarrier}
\title{When Do Unlabeled States Improve Markov Prediction?\thanks{\AIdisclosure}}
\author{Xinyu Chen \and Yiming Ma}
\date{2 December 2026}

\begin{document}
\maketitle
\begin{abstract}
A learner observes stationary Markov trajectories and predicts the successor of an independent state drawn at equilibrium. For one binary trajectory of $T$ transitions and $U$ independent states observed without successors, the minimax excess log loss is of order
$[1+\max\{0,\log(T/(1+U))\}]/T$ without a mixing guarantee. This risk has order $1/T$ exactly when $U=\Omega(T)$ as $T$ grows. For three or more states, even the exact stationary distribution leaves the minimax rate unchanged up to constants. We give matching finite-sample bounds for multiple paths and for contraction gaps bounded below by a known $\gamma\in[0,1/2]$. In the binary model, a predictor optimal over all chains pays a logarithmic penalty on iid sources. We determine how the penalty varies with the number of unlabeled states and the risk allowed on the full class.
\end{abstract}

\section{Introduction}
A simulator run at equilibrium can supply two kinds of data. A trajectory records consecutive states of one run. A snapshot records a single state of an independent run. To predict the next transition in a new run, one must sometimes forecast from a state that the training paths never visited.

In a binary chain, stationarity equates the probability flows in the two directions. Equilibrium measurements have long been used to infer a reverse transition rate from a forward rate \citep{stationary13,kinetics}. With finitely many snapshots, a rare state may be absent from both sources of training data. How accurately can its exit probability be predicted if the next run starts there? Table~\ref{tab:overview} gives the worst-case risk for one trajectory. With three states two unvisited states can have known equilibrium frequencies and still have interchangeable successors.

\begin{table}[!ht]
\centering
\begin{tabular}{@{}lcc@{}}
\toprule
Training information & Two states & $k\ge3$ states \\
\midrule
One trajectory & $\log(eT)/T$ & $\log k$ \\
Trajectory and $U$ independent states
 & $[1+\log^+(T/(1+U))]/T$ & $\log k$ \\
Trajectory and exact stationary law & $1/T$ & $\log k$ \\
\midrule
\multicolumn{3}{@{}p{0.93\linewidth}@{}}{\small\emph{Binary adaptation.} A rule optimal over all chains incurs order $\log(eT)/T$ on iid sources at $U=0$. With $U=T$ one rule achieves $O(1/T)$ on both classes.} \\
\bottomrule
\end{tabular}
\caption{Minimax excess log loss for one stationary trajectory of $T$ transitions with no mixing assumption, up to universal constants. The $U$ extra states have no observed successors. Here $\log^+x=\max\{0,\log x\}$.}
\label{tab:overview}
\end{table}

\section{The prediction experiment and its minimax risk}

Write $[k]=\{1,\ldots,k\}$, relabeling states from zero in the binary and three-state examples. A parameter consists of a transition matrix $P$ and a probability row vector $\pi$ with $\pi P=\pi$. The learner sees $m$ independent paths $(X_0,\ldots,X_T)$ with $X_0\sim\pi$ and transition kernel $P$, as well as $U$ iid draws from $\pi$ independent of the paths. Write $\mathcal D$ for these training observations. At test time the learner observes an independent $I\sim\pi$ and predicts $Y\sim P_I$, where $P_i$ denotes row $i$ of $P$. Its expected excess log loss in nats is
\begin{equation}\label{eq:risk}
 L(P,\pi,\hat P)=\sum_{i:\pi_i>0}\pi_i\,\E_{\mathcal D}D(P_i\Vert\hat P_i).
\end{equation}
Here $\hat P_i$ is the forecast at $i$ and $D$ is KL divergence with natural logarithms. We write $\Ber(p)$ for the Bernoulli law and $\hbin(p)=-p\log p-(1-p)\log(1-p)$ for its entropy, with $0\log0=0$. The expectation includes the learner's randomization. Convexity of KL allows deterministic rules throughout.

For a function $f$ on the states, write $(Pf)(i)=\sum_jP_{ij}f(j)$ and $\|f\|_{2,\pi}^2=\sum_i\pi_i f(i)^2$. Let $\Mcal_k(\gamma)$ consist of the pairs satisfying
\begin{equation}\label{eq:contraction}
 \|Pf\|_{2,\pi}\le(1-\gamma)\|f\|_{2,\pi}
 \quad\text{whenever }\E_\pi f=0,\qquad 0\le\gamma\le\tfrac12.
\end{equation}
For reversible chains this is a lower bound on the absolute spectral gap. In general it bounds the centered one-step operator norm on the support of $\pi$. At $\gamma=0$ all stationary pairs qualify, including reducible kernels with a specified invariant law. The learner knows $k,m,T,U$ and the stated bound $\gamma$. Write $\R_k^{(U)}=\inf_{\hat P}\sup_{(P,\pi)\in\Mcal_k(\gamma)}L$ and $\R_k=\R_k^{(0)}$. Write $\R_k^{(\pi)}$ when the rule receives the exact stationary distribution. The supremum in this last experiment still ranges over all admissible pairs. Set
\[
 N=mT,\qquad E=m[1+(T-1)\gamma]=\gamma N+(1-\gamma)m .
\]
For $d$ contexts and $b$ possible successors, put
\begin{equation}\label{eq:terms}
 \begin{aligned}
 A_{d,b}(N)&=\min\!\left\{\log b,\ \log\!\left(1+\frac{d(b-1)}{N}\right)\right\},\\
 B_{d,b}(E)&=\min\{1,d/E\}\log b .
 \end{aligned}
\end{equation}
All constants in $\asymp,\lesssim,\gtrsim$ are universal unless a subscript specifies dependence.

\begin{theorem}[Value of independent stationary states]\label{thm:snapshots}
Let $m,T\ge1$, $U\ge0$, and $0\le\gamma\le1/2$. Set $v=\min\{1,\max\{\gamma,(m+U)/N\}\}$. With two states,
\begin{equation}\label{eq:snapbin}
 \R_2^{(U)}(m,T,\gamma)\asymp\frac{\log(e/v)}{N},
 \qquad \R_2^{(\pi)}(m,T,\gamma)\asymp\frac1N .
\end{equation}
For $k\ge3$,
\begin{equation}\label{eq:main}
 \R_k^{(U)}(m,T,\gamma)\asymp\R_k^{(\pi)}(m,T,\gamma)
       \asymp\max\{A_{k,k}(N),B_{k,k}(E)\}.
\end{equation}
The lower bounds persist for irreducible, aperiodic kernels. One rule independent of $\gamma$ attains \eqref{eq:main}. For two states, $U\ge N$ suffices for a rule independent of $\gamma$ to attain order $1/N$ on the entire stationary class.
\end{theorem}

For binary trajectories alone, put $\lambda=\max\{1/T,\gamma\}$. The asymmetric smoothing rule in Appendix~\ref{sec:pathupper} gives the upper bound independently of the snapshot estimator. Together with the two-point lower bound of Section~\ref{sec:price} at $U=0$, it gives
\begin{equation}\label{eq:bin}
 \R_2(m,T,\gamma)\asymp\log(e/\lambda)/N.
\end{equation}
For $k\ge3$, $N$ determines how well the observed rows can be estimated. The quantity $E$ determines how often the learner has an opportunity to discover a different state. At fixed $N$, increasing $m$ changes only the coverage term in \eqref{eq:main}. Uniform consistency holds precisely when $N/[k(k-1)]\to\infty$ and $E/[k\log k]\to\infty$. A known invariant law leaves both requirements in place. The singleton alphabet has zero loss.

\section{Binary prediction with finitely many snapshots}\label{sec:information}

Write $a=P_{01}$ and $b=P_{10}$. When $a+b>0$, balance gives
$\pi_1=a/(a+b)$. If $\pi_1>0$, balance identifies $b=a(1-\pi_1)/\pi_1$ from $a$ and $\pi_1$. The empirical version is undefined when none of the snapshots equals one. We bound the risk of any forecast on such a record by comparing two possible values of $b$ at the same $a$.

\subsection{The price of missing a rare query row}\label{sec:price}
Take $v$ as in Theorem~\ref{thm:snapshots}. For sufficiently small $v$,
give equal prior probability to two chains with
\[
 a=\frac{1}{8N},\qquad b_0=\max\!\left\{\gamma,\frac{m+U}{8N}\right\},
 \qquad b_1=\frac12 .
\]
Both chains have positive entries and absolute gap at least $\gamma$.
Let $Z$ be the record in which every trajectory and every extra state is
zero, but the query is one. The joint mass of hypothesis $j$ and $Z$ is
\begin{equation}\label{eq:extraweights}
 w_j=\frac12\,
  \underbrace{\frac{a}{a+b_j}}_{\text{query is one}}\,
  \underbrace{(1+a/b_j)^{-(m+U)}}_{\text{starts and extra states are zero}}\,
  \underbrace{(1-a)^N}_{\text{no observed exit}} .
\end{equation}
In particular, each snapshot contributes one marginal likelihood factor,
exactly as an independent start does on this record.
We have $v/8\le b_0\le v$, $a\le b_0$ and $(m+U)a/b_j\le 1$ for both $j$.
Thus the middle factor is at least $e^{-1}$ and the last at least $7/8$.
The two joint masses satisfy
\[
 w_0\asymp (Nv)^{-1},\qquad w_1\asymp N^{-1}.
\]
Conditional on $Z$, the optimal exit forecast under log loss is the posterior
mean $q_*=(w_0 b_0+w_1 b_1)/(w_0+w_1)\lesssim v$. Under hypothesis 1
the true exit probability is $1/2$. Its contribution alone to Bayes risk is
\[
 w_1D(\Ber(1/2)\Vert\Ber(q_*))
 \ \ge\ w_1\big[\tfrac12\log(1/q_*)-\log 2\big]
 \ \gtrsim\ \frac{\log(1/v)}{N}.
\]
Both hypotheses share the same $a$. Thus even a learner told the
common-state exit rate $a$ in advance pays this logarithmic price for
small $v$.

There is also a cost that survives exact knowledge of $\pi$. Take symmetric
kernels with both exits $\theta_\pm=1/2\pm 1/(16\sqrt{N})$. They have the
same uniform stationary law and gap at least $1/2$. The panel is equivalent
to $N$ independent Bernoulli flips and $m$ independent fair starts. The
snapshots and query are fair under either sign. By
$D(p\Vert q)\le(p-q)^2/[q(1-q)]$ the training KL is less than $1/4$.
Pinsker's inequality gives a constant lower bound on the average error of
any sign test. Decoding the sign from which side of $1/2$ the forecast
falls on, each mistake costs at least $2/(16^2 N)$ in row KL. This proves
the $c/N$ lower bound, covers $v$ bounded away from zero, and together with
\eqref{eq:extraweights} gives the lower half of \eqref{eq:snapbin}.

\subsection{An estimator attaining the binary rate}\label{sec:estimator}
The estimator uses the snapshots to choose how much probability to assign
to an unobserved exit. For $U>0$, count the first $n=\min(U,N)$ snapshots
at each state ($K_i$), put $r=N/n$, and set $D_i=r(1+K_i)$.
Use a pilot block to set a quota $h=\lfloor S_i/4\rfloor$, where $S_i$ is
the number of visits to $i$ in that block. From the fit block take the first
$h$ successors at $i$ and count its exits $C_i$. If the quota is missed
set $h=C_i=0$. The exit forecast is
\begin{equation}\label{eq:forecast}
 \widehat q_i=\frac{C_i+\eta_i(h)}{h+1+\eta_i(h)},\qquad
 \eta_i(h)=\frac{h+1}{h+1+D_i}.
\end{equation}
Appendix~\ref{sec:quota} specifies the split, including one-transition
paths and the uniform rule at $m=T=1$. On a zero or missed quota, \eqref{eq:forecast} assigns exit
probability $1/(2+D_i)$. Repeated snapshots of a row increase $D_i$ and make this fallback
smaller.

The count $K_i\sim\mathrm{Bin}(n,\pi_i)$ is independent of both trajectory
blocks. The binomial inverse-count identity gives $\pi_i\E[1/D_i]\le1/N$.
Write $p$ for the true exit probability and $x=N\pi_i p$. Call the pilot good if
$S_i$ is between one half and three halves of its mean. A bad pilot or an
unfilled quota has probability at most
$C e^{-c x}$ (Appendix~\ref{sec:snapshots}). Conditional on the pilot,
generate fit labels from an independent stream for each row. On a filled
quota this couples the estimate to the first $h$ iid labels. Dropping the
success indicator from their nonnegative loss avoids conditioning those
labels on how often the row was visited. The good-pilot contribution is at
most $C\log(er)/N$ per row. On the remaining events the inverse-count bound
and the exponential tail bound their contribution by
\[
 \frac{C}{N}\big[1+x e^{-cx}\{1+\log(1+r+x)\}\big]
 \lesssim \frac{\log(er)}{N}.
\]
With known $\pi$ one can take $D_i=1+N\pi_i$ and obtain $C/N$.
Combining the snapshot rule with the trajectory-only estimator of Appendix~\ref{sec:pathupper}
by choosing the smaller guarantee yields $C\log(e/v)/N$, since
$\max(m,U)\le m+U\le2\max(m,U)$.

For one path and $\gamma=0$, taking $U=\lfloor T/\log T\rfloor$ still costs
$\Theta((1+\log\log T)/T)$ as $T\to\infty$, whereas every $U\ge cT$
for fixed $c>0$ achieves $O_c(1/T)$.

\section{What the exact stationary law leaves unresolved}\label{sec:known}
A learner given $\pi$ can generate any number of independent snapshots. A lower bound with $\pi$ known therefore holds for every $U$. We choose a common $\pi$ within each family of kernels so that disclosing it reveals nothing about the hidden parameter.

\subsection{The first obstruction occurs at three states}\label{sec:three}
Fix $\pi=(1/2,1/4,1/4)$ on $\{0,1,2\}$. Draw a fair bit $H$. Let $S_0$
be the identity and $S_1$ interchange 1 and 2 while fixing 0. Both preserve
$\pi$. With one path and $T\ge1$, a start at either 1 or 2 reveals the bit
on the first transition. A start at 0 produces an all-zero path for both
bits. If the independent query is then 1 or 2, the two possible successors
are different point masses and the best prediction splits its mass equally
between them. The exact Bayes risk, with $\pi$ disclosed, is
\[
 \Pr(X_0=0)\Pr(I\in\{1,2\})\log 2=\tfrac14\log 2 .
\]
This hidden-pair mechanism is already present in
\citet[eq.~(42)]{han}. Appendix~\ref{app:han} gives the direct reduction.

The obstruction also occurs at each finite horizon with strictly positive
transition matrices. Take
$P_H^\varepsilon=(1-\varepsilon)S_H+\varepsilon\one\pi$, where $\one$ is the column of ones and
$0<\varepsilon<1$. Both kernels are reversible and aperiodic with the
same invariant law. Under either bit, the probability of an all-zero
training path and a query in $\{1,2\}$ is
$(1-\varepsilon/2)^T/4$. The posterior bit on this event is fair even
after any number of snapshots. At either query the true rows have total
variation $1-\varepsilon$, so each is at distance $(1-\varepsilon)/2$
from the optimal mixture. Write $c_\varepsilon=1-\varepsilon/2$.
Under either bit the successor lies in the rare pair with probability
$c_\varepsilon$. Within that pair the competing rows have complementary
Bernoulli parameters $t=\varepsilon/(4c_\varepsilon)$ and $1-t$.
Thus the exact contribution of this record (summing over both rare queries)
is $c_\varepsilon^{T+1}[\log 2-\hbin(t)]/4$, which tends to $\log 2/4$
as $\varepsilon\downarrow0$ at fixed $T$. Pinsker also gives
the explicit lower bound
\begin{equation}\label{eq:positivepair}
 (1-\varepsilon/2)^T(1-\varepsilon)^2/8 .
\end{equation}
In particular, $\varepsilon=1/(2T)$ gives at least $3/128$ nats for
every $T\ge1$. For fixed
$\varepsilon>0$ the probability of that training record tends to zero.

\subsection{How the obstruction scales with coverage}\label{sec:mainmatching}
For $k\ge33$, take the largest even $r\le k-1$. Give each of $r$ rare
states mass $w=1/(16\max\{r,E\})$ and divide the rest among the common
states with positive weights. Draw a uniform perfect matching on the rare
states. Let $S$ exchange partners and fix the common states. The kernel
$(1-\gamma)S+\gamma\one\pi$ has centered operator norm $1-\gamma$,
since $S$ preserves $\pi$.

Give the learner the refresh coins, the state drawn at every start or refresh,
and its partner whenever that state is rare. These disclosures determine the
whole panel because between refreshes the chain alternates
within one pair or stays at a common state. There are $m(1+T\gamma)\le 3E/2$
such draws in expectation, including the final transition. Write $H$ for
the number of rare states whose partners remain hidden. Each rare draw
reveals at most two states, so $\E(r-H)\le 3Erw\le3r/16$ and
$\Pr(H\ge r/2)\ge5/8$. Conditional on the oracle data, the remaining
matching is uniform. A fresh query lies among its hidden states with
probability $Hw$. Its mate is uniform on $H-1$ candidates.

Under log loss the optimal posterior risk is the conditional mutual
information between the matching and the successor. Revealing the
independent test refresh coin gives $(1-\gamma)\log(H-1)$ on this query,
because a non-refresh output identifies the mate. Withholding that coin
reduces the information by at most its binary entropy $\hbin(\gamma)$.
For $H\ge r/2$, $k\ge33$ and $\gamma\le1/2$, the difference is at least
$c\log k$. Weighting by $Hw$ and the oracle event proves the coverage
lower bound $c\min\{1,k/E\}\log k$.

For $3\le k<33$, give two rare states mass $w=1/(16E)$ each, and let a
fair bit fix or interchange them. The oracle sees neither rare state with
probability at least $1-3Ew\ge13/16$. Conditional on a rare query the
two rows still have total variation $1-\gamma$. The mixture argument of
Section~\ref{sec:three} gives a constant loss, hence an unconditional
bound of order $1/E$, which suffices for this bounded range of $k$.

\subsection{Estimating observed rows with both marginals fixed}\label{sec:mainrow}
Consider $M$ independent labeled pairs with uniform input on $[d]$, where
$d\ge2$ is a power of two. Their conditional output distributions are the
rows of a doubly stochastic matrix $H$. Every such $H$ has uniform output
marginal. Even given both marginals, predicting the output at a uniform
input costs at least $cA_{d,d}(M)$ in worst-case expected KL.

\paragraph{Few observations per cell.}
When $\min(d,d^2/(8M))\ge4$, let $r$ be the largest power of two at
most this minimum. Divide each alphabet into $g=d/r$
groups. In each of the $g^2$ group pairs choose an independent uniform
bijection. An input selects an output group uniformly, then emits its
assigned partner in that group. Every column sums to one. In a particular
group pair the number $S$ of revealed assignments has
$\E S\le M/g^2\le r/8$. Conditional on the data, each remaining input
has a uniform partner among $r-S$ outputs. Grouping the KL by output
group gives a conditional Bayes loss of at least
$(1-S/r)\log(r-S)$ averaged over inputs in this group, taken as zero at
$S=r$. With probability at least $3/4$, $S\le r/2$. Averaging all group
pairs gives $c\log r\gtrsim A_{d,d}(M)$.

\paragraph{Many observations per cell.}
Partition the table into $2\times2$ blocks. Choose a fair sign $z$ per
block independently. Its diagonal entries are $(1+\eta z)/d$ and its
off-diagonal entries $(1-\eta z)/d$ with
$\eta=\min(1,d/\sqrt M)/16$. The signs cancel in every row and column
sum. Reversing one sign costs at most $12\eta^2/d^2$ in single-pair KL.
Even with the other signs given, Pinsker's inequality leaves at least
$1/4$ error in testing that sign after $M$ observations. Decode it by
ordering the two probabilities predicted in the first row of its block.
On a mistake, Bernoulli Pinsker within the column pair gives at least
$\eta^2/2$ in conditional KL, weighted by $1/d$ for the row and $2/d$
for the column pair. Summing the $d^2/4$ blocks gives
$c\min(1,d^2/M)$. This covers the remaining regime $d<4$ or $M>d^2/32$.

\paragraph{Embedding in a chain.}
For $k\ge4$, choose the largest power of two $d\le k/2$ and take
$d$ input states and $d$ output states. Let $u$ be uniform on the input
states. From input $i$ use $(1-\alpha)u+\alpha H_i$, with $\alpha=1/4$.
From an output return to $u$. The total invariant masses on the groups
are $1/(1+\alpha)$ and $\alpha/(1+\alpha)$, uniform within both groups
for every $H$. Write $P=(1-\alpha)\one u+\alpha K$, where $K$ uses
$H_i$ from input $i$ and $u$ from any output.
Conditional variance and stationarity give
$\Var_\pi(Pf)\le\alpha^2\Var_{\pi K}(f)\le\alpha\Var_\pi(f)$,
so the gap is at least $1/2$.

At most $M=m(T+1)\le2N$ iid pairs simulate the panel. Use each new input's
pair to supply its state and reserve its label for a possible transition
to an output. A stationary start in the output group uses a fresh label.
The coin choosing an output from an input has success probability $\alpha$ for every $H$. At an input query, grouped KL is at
least $\alpha$ times the KL for predicting $H_i$ conditional on the output
group. The iid lower bound therefore gives $c A_{k,k}(N)$ even with the
exact invariant law. Fixed-probability state splitting fills unused states.
Mixing $H$ with a small uniform component preserves both marginals and
yields irreducible chains (Appendix~\ref{sec:fixed-margins}). At $k=3$,
split a state of the symmetric binary prior in Section~\ref{sec:price}.
Its $c/N$ bound suffices for $A_{3,3}(N)$.

\subsection{One predictor attains both terms}\label{sec:mainupper}
Split each path into a pilot block and a fit block of equal length,
discarding the last transition if necessary. With $T=1$, split the
independent paths instead. Use a uniform forecast when $m=T=1$.
If row $i$ occurs $S_i$ times in the pilot, set $h_i=\lfloor S_i/4\rfloor$.
When the fit block supplies $h_i$ visits, use the first $h_i$ successors
and add one to each of their $k$ cell counts before normalizing. Return the
uniform row on a missed quota. The rule uses neither $\pi$ nor $\gamma$.

The final visit count can depend on earlier successors. To bound the loss,
generate the fit block by drawing at each visit from that row's own iid
stream, independent of the pilot. On a filled quota the forecast agrees
with the one from the first $h_i$ stream entries. Dropping the success
indicator can only increase their expected nonnegative loss, so the iid
multinomial bound $\log(1+(k-1)/(h_i+1))$ applies. Write $\mu_i=\E S_i$.
If $S_i\in[\mu_i/2,3\mu_i/2]$, then $h_i+1\gtrsim1+N\pi_i$.
The occupancy bound puts the probability of a pilot outside this range
or a missed quota at $O(\min\{1,(E\pi_i)^{-1}\})$ for $\pi_i>0$.
On a bad pilot the virtual iid risk is at most $\log k$, and the uniform
fallback also costs at most $\log k$ (Appendix~\ref{sec:quota}).
Weighting the rows by their fresh-query probabilities gives
\[
 L\lesssim
 \sum_{i:\pi_i>0}\pi_i\log\!\left(1+\frac{C(k-1)}{1+N\pi_i}\right)
 +\log k\sum_i\min\{\pi_i,E^{-1}\}.
\]
For the first sum, Jensen's inequality and
$\sum_i\pi_i/(1+N\pi_i)\le k/N$ give $\log(1+Ck(k-1)/N)$.
Each logarithm is also at most $\log(1+C(k-1))$, giving the cap of
order $\log k$. The second sum without $\log k$ is at most $\min(1,k/E)$.
Thus the same forecast attains $O(A_{k,k}(N)+B_{k,k}(E))$, within a
constant of the larger of the two lower bounds.

\paragraph{Fast-mixing corollary.}
At gap guarantee $\gamma=1/2$, revealing the exact stationary law leaves
the minimax row-estimation rate unchanged. For every $k\ge3$,
\[
 \R_k^{(\pi)}(m,T,1/2)\asymp \R_k^{(0)}(m,T,1/2)\asymp A_{k,k}(N).
\]
Indeed, $E=(N+m)/2\ge N/2$. With $t=\min(1,k/N)$, concavity of the
logarithm gives $A_{k,k}(N)=\log(1+(k-1)t)\ge t\log k$. Thus
$B_{k,k}(E)\le2A_{k,k}(N)$. The preceding upper bound is therefore
$O(A_{k,k}(N))$, and the fixed-marginal family in Section~\ref{sec:mainrow}
gives the reverse inequality.

\section{The price of adaptation}\label{sec:adapt}

For a fixed binary prediction rule, let $L_0$, $L_{1/2}$, and $L_{\mathrm{iid}}$ be its worst-case risks on $\Mcal_2(0)$, on $\Mcal_2(1/2)$, and on the memoryless sources (identical rows), respectively. The rule is given no mixing guarantee.
\begin{theorem}[Binary adaptation from trajectories]\label{thm:adapt}
With $U=0$, for $\log(eT)\le u\le T$ there is one rule with
\[
 NL_0\le Cu,\qquad NL_{1/2}\le C\log(eT/u).
\]
For each $A>0$, every rule with $NL_0\le Au$ satisfies $NL_{\mathrm{iid}}\ge c_A\log(eT/u)$.
\end{theorem}
At $u=\log(eT)$ the unrestricted guarantee is optimal. On iid sources, a rule meeting it incurs worst-case risk of order $\log(eT)/N$ as $T$ grows, while knowing the iid model in advance gives order $1/N$.

\begin{corollary}[Adaptation with additional states]\label{cor:snapadapt}
Suppose $0\le U\le N$. Put $R=\max\{1,N/(m+U)\}$. For $\log(eR)\le u\le R$ one rule satisfies $NL_0\le Cu$ and $NL_{1/2}\le C\log(eR/u)$. For each $A>0$, every rule with $NL_0\le Au$ has $NL_{\mathrm{iid}}\ge c_A\log(eR/u)$.
\end{corollary}

To see the lower bound in the corollary, assume $R>1$ and use the same
all-zero panel and snapshots with query one as in \eqref{eq:extraweights}.
On the slow chain $a=1/(8N)$, $b=1/(8R)$ this event has probability at
least $cR/N$. A rule with $NL_0\le Au$ must therefore use an exit
forecast $q$ satisfying $D(\Ber(b)\Vert\Ber(q))\le C A u/R$.
Because $D(\Ber(b)\Vert\Ber(q))\ge(1-b)q-\hbin(b)$ and
$\hbin(b)\lesssim\log(eR)/R$, we obtain $q\lesssim(1+A)u/R$.
For an iid source with rare-symbol probability $a$, the same record
has probability $a(1-a)^{N+m+U}\gtrsim1/N$, but its true exit
probability is $1-a$. Its KL contribution gives
$NL_{\mathrm{iid}}\ge c\log(R/u)-C_A$. Under any iid source the panel, snapshots and query together contain
$N+m+U+1\le4N$ iid symbols. The Bernoulli case of Lemma~\ref{lem:iid}
therefore gives $NL_{\mathrm{iid}}\ge c_0$, including $R=1$. Appendix~\ref{sec:snapshots} proves the matching upper bound by
tuning the snapshot-dependent smoothing in \eqref{eq:forecast}. With $U=N$
one rule has $O(1/N)$ risk simultaneously on the unrestricted and iid classes.

\section{Relation to prior work}
\citet{gopfert19} study when unlabeled examples improve classification rates.
Here the label is the successor of the context and also becomes the next
context in its training trajectory. The unconstrained categorical experiment
in Appendix~\ref{sec:categorical} isolates the role of this feedback. With binary exogenous contexts and binary labels, the one-path worst-case
risk stays bounded away from zero. \citet{zhuSSL} derives semisupervised
risk bounds for regular parametric iid models. In our binary model the
marginal depends on $(a,b)$ only through $a/(a+b)$ and either rate may
approach zero with the sample size. Equilibrium-constrained estimation
\citep{stationary13,kinetics} and likelihoods combining longitudinal and
cross-sectional samples \citep{crosssection} motivate using stationary
information.

\citet{hao} use the stationary-weighted row KL in \eqref{eq:risk} under
a fixed positive transition floor. Binary frozen coding studies the same
expected loss \citep{hostisit}, and independent test-word prediction has
sharp interior asymptotics \citep{batch}. Appendix~\ref{app:coding}
compares their assumptions and boundary statements. \citet{han} forecast
at the training trajectory's terminal state. Their hidden-block and binary
families already yield two trajectory-only lower bounds here
(Appendix~\ref{app:han}). Other prediction criteria include squared error across independent trajectories
\citep{tu}, missing stationary mass \citep{wing}, and log loss for a
continuation or an independent sequence \citep{han24,yuksel}.

\section{Sample allocation and scope}
\begin{figure}[!htb]
\centering
\includegraphics[width=\linewidth]{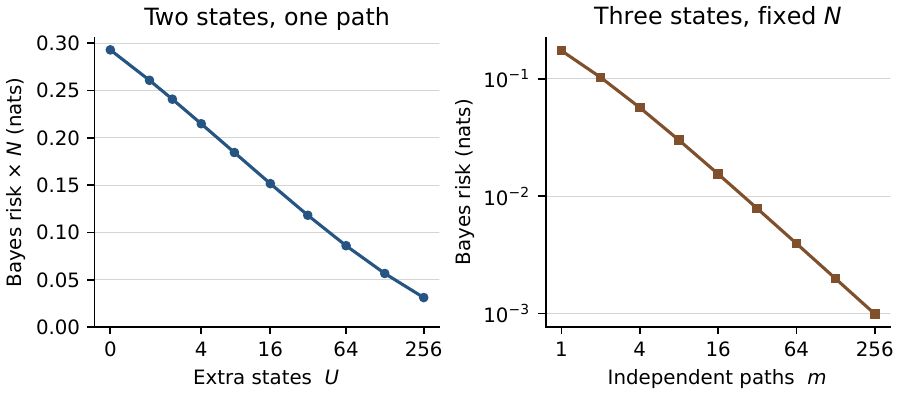}
\caption{Each point is a minimax lower bound from a prior chosen for that sample allocation ($N=256$, $\gamma=0$). Left, $N$ times the Bayes risk for one binary path. The two equiprobable kernels share $a=1/(8N)$. Their other exits are $b_1=1/2$ and $b_0=(1+U)/(8N)$, so the prior changes with $U$. Right, the three-state hidden pair has known $\pi$ and risk $w(1-w)^m\log 2$ for $T=N/m$. Its total rare-state mass $w=1/(m+1)$ changes with $m$. Appendix~\ref{app:figure} gives the finite sums.}
\label{fig:allocation}
\end{figure}

At fixed $N=mT$, another independent start increases $E=\gamma N+(1-\gamma)m$ whenever it replaces part of an existing path. For $k\ge3$ this can improve coverage where additional isolated states cannot. With two states, snapshots constrain the relative exit rates and transitions still identify their common scale. Figure~\ref{fig:allocation} shows finite-prior risks for the two sampling decisions. The guarantees assume independent equilibrium runs with a common kernel. Rates as the contraction guarantee tends to one and forecasts given a longer test prefix remain open here.

The quota predictor takes two passes over the paths. For $k$ Markov states it constructs the full prediction matrix in $O(N+k^2)$ operations and $O(k^2)$ words. The binary predictor also reads at most $\min(U,N)$ snapshots and stores two extra counts.
\label{main:end}
\beforereferences
\bibliography{references}
\clearpage
\appendix
\section{Categorical prediction with dependent contexts}\label{sec:categorical}

Each of $m$ independent, identically distributed trajectories supplies $T$ pairs $(U_t,V_t)\in[d]\times[b]$. The context marginal is $\pi$ at every time. Conditional on the observed past and $U_t=i$, the label has a common law $p_i$. Later contexts may depend on earlier labels. For all times in a path and each $i$, assume the one-sided covariance bound
\begin{equation}\label{eq:cov}
 \Cov(\one_{\{U_t=i\}},\one_{\{U_{t+h}=i\}})
 \le \pi_i(1-\pi_i)(1-\gamma)^h,\qquad h\ge1 .
\end{equation}
At $\gamma=0$ the bound is automatic. The test covariate is an independent draw from $\pi$ and its conditional label law is $p_i$. Denote the minimax risk in the analogue of \eqref{eq:risk} by $\R^{\mathrm{cat}}_{d,b}$.

\begin{theorem}[Categorical trajectories]\label{thm:cat}
For $d,b\ge2$, $m,T\ge1$, and $0\le\gamma\le1/2$,
\[
 \R^{\mathrm{cat}}_{d,b}(m,T,\gamma)
       \asymp \max\{A_{d,b}(N), B_{d,b}(E)\}.
\]
One proper estimator attains the bound for all $\gamma$. Lower bounds already hold with exogenous Markov contexts and labels independently drawn given those contexts.
\end{theorem}
For example, with two contexts, binary labels and fixed $m$, the unrestricted risk has a positive lower bound as $T$ grows. The vanishing binary rate in \eqref{eq:bin} uses the fact that each label becomes the next state. For Markov data $U_t=X_{t-1}$, $V_t=X_t$ and \eqref{eq:contraction} implies \eqref{eq:cov} by Cauchy--Schwarz applied to the centered state indicator and $P^h$.

\subsection{An estimator which separates visits from labels}\label{sec:quota}

If $T\ge2$, set $\ell=\lfloor T/2\rfloor$ and use the first $\ell$ pairs of each trajectory as a pilot and the next $\ell$ for estimation. If $T=1$ and $m\ge2$, use $\lfloor m/2\rfloor$ separate trajectories per part. Discard the extra transition or trajectory when necessary. Each part has the same size $K\ge N/3$. For $m=T=1$, a uniform rule suffices throughout.

For row $i$, let $S_i$ and $F_i$ be its pilot and estimation visit counts. Fix the quota $h_i=\lfloor S_i/4\rfloor$. If $F_i\ge h_i$, take the first $h_i$ labels observed at $i$ in the estimation part, using a fixed trajectory order, and apply add-one smoothing on $[b]$. A zero quota gives the uniform distribution. If $F_i<h_i$, also return the uniform distribution. For binary Markov prediction only, use the different row rule specified in Section~\ref{sec:binary}. For Markov prediction set $d=b=k$.

\begin{lemma}[Occupancy]\label{lem:visits}
For $\pi_i>0$, put $\mu_i=K\pi_i$. The pilot event $G_i=\{\mu_i/2\le S_i\le3\mu_i/2\}$ and the estimation count obey
\[
 \Prob(G_i^c)+\Prob(F_i<\mu_i/2)\ \lesssim\
       \min\{1,(E\pi_i)^{-1}\}.
\]
On $G_i$, $h_i+1\ge c(1+N\pi_i)$ and $h_i\le3\mu_i/8$.
\end{lemma}
\begin{proof}
On a block of length $\ell$, summing \eqref{eq:cov} bounds the variance of the row count by
$\ell\pi_i\min\{\ell,2/\gamma\}$, with $2/0=\infty$. Sum variances across independent paths. Dividing by $\mu_i^2$ gives a bound of order $1/\{m[1+(T-1)\gamma]\pi_i\}$ because $\ell\ge T/3$. At $T=1$ the blocks comprise independent initial-state draws. Chebyshev's inequality and the definition of the quota finish the proof.
\end{proof}

\begin{lemma}[Virtual row draws]\label{lem:virtual}
Conditional on the pilots, a row's first $h_i$ estimation labels can be taken from the first $h_i$ entries of an iid stream with law $p_i$ whenever the quota is met. The whole stream can be realized independently of the pilots. For any nonnegative loss, the expected loss of the smoothed row multiplied by $\one_{\{F_i\ge h_i\}}$, conditional on the pilots, is bounded above by its ordinary iid risk at sample size $h_i$.
\end{lemma}
\begin{proof}
After the pilots, generate each next context from its conditional law given that trajectory's past, using fresh randomness. At a visit to $i$ consume the next entry of an independent pre-generated $p_i$ stream. Restart with the appropriate conditional initial state or history for each trajectory. Conditional factorization gives the original joint law, including deterministic feedback from labels to subsequent contexts. Unused entries can be filled in to any length. On success the row equals its virtual iid estimate. Dropping the success indicator bounds its nonnegative loss. Conditioning the stream on the observed final count would generally change its law.
\end{proof}

For $h$ iid labels, let $C_j$ count the occurrences of label $j$. The add-one distribution is $\hat p_j=(C_j+1)/(h+b)$. The binomial identity
\[
 \E[(C_j+1)^{-1}]=\frac{1-(1-p_j)^{h+1}}{(h+1)p_j}\quad (p_j>0)
\]
and Jensen's inequality give $\E D(p\Vert\hat p)\le\log(1+(b-1)/(h+1))$. In particular this virtual risk is always at most $\log b$. On $G_i$ use its bound at $h_i+1\gtrsim 1+N\pi_i$. On $G_i^c$ use $\log b$. The fallback costs at most $\log b$ and is invoked on a subset of $G_i^c\cup\{F_i<\mu_i/2\}$. Lemmas~\ref{lem:visits} and~\ref{lem:virtual} now give
\begin{equation}\label{eq:upper}
 L\ \lesssim\
 \sum_{\pi_i>0}\pi_i\log\!\left(1+\frac{C(b-1)}{1+N\pi_i}\right)
 +\log b\sum_{\pi_i>0}\pi_i\min\{1,(E\pi_i)^{-1}\}.
\end{equation}
The first sum is at most $\log(1+Cd(b-1)/N)$ by concavity and the second sum without $\log b$ is at most $\min(1,d/E)$. Independently, Lemma~\ref{lem:virtual} and the uniform fallback bound total risk by $2\log b$. Together these inequalities prove the categorical and $k\ge3$ Markov upper bounds, including the alphabet cap.

\section{Matching lower bounds for three or more states}\label{sec:lower}

All the priors below have finite support. For a latent parameter $\Theta$, training data $Z$ and an observed query $I=i$, the posterior predictive law minimizes average KL. At $I=i$ its Bayes risk is the conditional mutual information $\mathrm{I}(\Theta;Y\mid Z,I=i)$, averaged over $Z$ conditional on $I=i$. This follows by adding and subtracting the log posterior predictive mass. Providing extra information or simulating the data from a more informative experiment can only lower the optimal Bayes risk.

\begin{lemma}[Multinomial row cost]\label{lem:iid}
For each $b\ge2$ and integer $s\ge0$ there exists a prior on $b$-point distributions with iid Bayes KL risk at $s$ observations at least
$c\log(1+(b-1)/(s+1))$.
\end{lemma}
\begin{proof}
If $b\ge8(s+1)$, draw a uniform subset of size $r=2(s+1)$ and put uniform mass on it. After observing $j\le s$ distinct labels the posterior is uniform on supports containing them. Conditional risk at the posterior predictive is
$((r-j)/r)\log((b-j)/(r-j))\ge\tfrac12\log(b/r)$.
For the remaining range, take $d'=\lfloor b/2\rfloor$ pairs, with masses $(1\pm\eta)/(2d')$ inside each pair and independent fair signs. Any extra coordinate has zero mass. Choose $\eta=\tfrac18\min\{1,\sqrt{d'/(s+1)}\}$. Flipping one sign has single-sample KL $(\eta/d')\log((1+\eta)/(1-\eta))\le3\eta^2/d'$. The $s$-sample total variation between neighboring signs is below $1/2$ by Pinsker's inequality. Even given all other signs, deciding this sign has average error at least $1/4$. Infer a sign from the ordering of the two predicted probabilities. A mistaken sign contributes at least $\eta^2/(2d')$ to the within-pair part of KL by the grouped KL chain rule and Bernoulli Pinsker inequality. Zero predicted mass on a true pair gives infinite loss. Summing gives $c\min\{1,(b-1)/(s+1)\}$, comparable to the stated logarithm when $b<8(s+1)$.
\end{proof}

For $M$ iid labeled pairs with uniform contexts on $[d]$, draw each row independently using the prior of Lemma~\ref{lem:iid} at $s=\lceil2M/d\rceil$. The count in a given query row is binomial, independent of the row law, and is at most $s$ with probability at least $1/2$. Other rows contain no information about this one. Bayes risk for a fixed prior decreases with sample size, by discarding excess samples. The risk is at least
\begin{equation}\label{eq:rowlb}
 c\log\!\left(1+\frac{b-1}{1+M/d}\right)\ \gtrsim\ A_{d,b}(M).
\end{equation}
The comparison follows by considering $M\le d$ and $M>d$ separately. This proves the sampling lower bound in Theorem~\ref{thm:cat}.

\paragraph{Coverage with separate labels.}
Give $d-1$ rare contexts each mass $w=1/(8\max\{d,E\})$ and assign the remaining mass to one common context. Use a stationary refresh process \citep{sticky,wing}. Start at $\pi$, stay at the current context with probability $1-\gamma$, and otherwise refresh from $\pi$. Lag-$h$ indicator covariance equals $(1-\gamma)^h\pi_i(1-\pi_i)$. Give each rare context an independent, uniform, deterministic label in $[b]$. The exact probability that the panel misses a specified rare context is $(1-w)^m(1-\gamma w)^{m(T-1)}$. Starts and refreshes give $E$ draws from $\pi$ in expectation, so the union bound puts the probability of any visit to that context at most $Ew\le1/8$. A fresh query at an unseen rare context incurs Bayes loss $\log b$. The lower bound is at least $(7/8)(d-1)w\log b\gtrsim B_{d,b}(E)$. This completes Theorem~\ref{thm:cat}.

\subsection{Embedding the row cost in a rapidly mixing chain}

For $k\ge3$, partition the states into inputs $A$ of size $d=\lfloor k/2\rfloor$ and outputs $B$ of size $b=k-d$. Write $u$ for the uniform law on $A$ and set $\alpha=1/4$. Choose arbitrary $p_i$ on $B$ for $i\in A$. The kernel from $i\in A$ is $(1-\alpha)u+\alpha p_i$, and the kernel from every $j\in B$ is $u$. The stationary masses on $A$ and $B$ are $1/(1+\alpha)$ and $\alpha/(1+\alpha)$, with normalized laws $u$ and $\bar p=d^{-1}\sum_i p_i$. A query conditional on $I\in A$ is uniform and reveals no parameter information.

Write $P=(1-\alpha)\one u+\alpha K_0$ with $K_0$ stochastic, where $\one u$ denotes identical rows $u$. Then
\[
 \Var_\pi(Pf)=\alpha^2\Var_\pi(K_0 f)
 \le\alpha^2\Var_{\pi K_0}(f)\le\alpha\Var_\pi(f).
\]
The last step uses $\pi=(1-\alpha)u+\alpha\pi K_0$ and total variance. Thus the chain satisfies \eqref{eq:contraction} even at $\gamma=1/2$.

The training paths can be simulated from $M=m(T+1)\le2N$ iid pairs $(J,Z)$ with $J$ uniform on $A$ and $Z\sim p_J$. Choose each initial phase $A$ or $B$ with its stationary mass. At each new $A$ state consume a fresh pair, use its $J$ as the state, and reserve its $Z$ for a possible transition to $B$. An independent coin with success probability $\alpha$ decides that transition. A new $A$ state follows either a failed coin or a $B$ state. For a stationary start in $B$, use the $Z$ from a fresh pair and discard its $J$. This consumes at most one pair per state position and gives the exact path law. On an $A$ query the grouped KL is at least $\alpha$ times the conditional-on-$B$ KL for $p_i$ against the normalized prediction on $B$. Zero predicted $B$ mass gives infinite loss. Applying \eqref{eq:rowlb} in the more informative iid experiment and multiplying by $\alpha/(1+\alpha)$ gives $cA_{k,k}(N)$, since $d\asymp k$ and $b-1\asymp k-1$. At $k=3$ the embedding has $d=1$, $b=2$. The sole input is deterministic, so Lemma~\ref{lem:iid} applies directly to its $M$ Bernoulli labels. This is the $d=1$ row calculation in \eqref{eq:rowlb}, of order $1/N\asymp A_{3,3}(N)$.

\subsection{Coverage and irreducibility}\label{sec:matching}
Section~\ref{sec:mainmatching} proves the coverage bound, including disclosure of the exact stationary weights.
\paragraph{Irreducibility.}
The coverage examples have strictly positive $\pi$. At $\gamma=0$ an extra refresh of probability $\varepsilon>0$ yields irreducible, aperiodic chains with the same $\pi$. In the row-cost family replace every $p_i$ by $(1-\varepsilon)p_i+\varepsilon\uniform(B)$, preserving the contraction proof and making the chain irreducible and aperiodic via self-loops on $A$. For fixed $k,m,T$, each lower bound uses a finite prior. Its Bayes risk is $H(Y\mid\mathcal D,I)-H(Y\mid\Theta,\mathcal D,I)$, continuous in the finite joint law even at zero cell mass. Taking $\varepsilon$ to zero preserves the lower bounds for the irreducible, aperiodic class.

\section{The binary exception}\label{sec:binary}

Write $a=P_{01}$, $b=P_{10}$, $s=a+b$, and $p_i$ for the probability of exiting row $i$. For $s>0$, stationarity gives $\pi_0=b/s$ and $\pi_1=a/s$. For two positive stationary masses the lag-$h$ indicator covariance is $\pi_i(1-\pi_i)(1-s)^h$, since a centered binary function is an eigenfunction with eigenvalue $1-s$. Lemma~\ref{lem:visits} then holds with the stronger count parameter
\[
 E_s=m[1+(T-1)\min(s,1)] .
\]
For $0\le s\le1$ this follows as before. For $s>1$ the weighted covariance sum $\sum_{h=1}^{\ell-1}(\ell-h)(1-s)^h$ is nonpositive by grouping consecutive odd/even lags. At $s=0$ the crude block variance bound suffices.

\subsection{Trajectory-only upper bound by asymmetric smoothing}\label{sec:pathupper}

Use the same quotas. From $h$ labels in a row, with $C$ observed exits, predict an exit with probability
\[
 q_\lambda(C,h)=\frac{C+\lambda}{h+1+\lambda},
 \qquad \lambda=\max\{1/T,\gamma\}.
\]
On a failed quota use $q_\lambda(0,0)$. The row smoothing is a standard self-transition Dirichlet prior. With fixed two-state base law $(1/2,1/2)$, setting $\alpha=2\lambda$ and $\kappa=1-\lambda$ in \citet[eq.~(5.1)]{fox} gives stay and exit pseudocounts $1$ and $\lambda$. For $h$ iid labels let $r_h(p)$ be the expected Bernoulli KL at true exit probability $p$.

\begin{lemma}[Two binomial bounds]\label{lem:binrow}
For $0<\lambda\le1$ and $h\ge0$,
\[
 r_h(p)\le \frac{3+\log(1/\lambda)}{h+1},\qquad
 r_h(p)\le p\log(2/\lambda)+\frac{\lambda}{h+1}.
\]
\end{lemma}
\begin{proof}
Compare to add-one smoothing, whose risk is at most $1/(h+1)$. The increase is bounded above by $p\,\E\log[(C+1)/(C+\lambda)]$. At $C=0$, use $p(1-p)^h\le1/(h+1)$. For $C>0$ the logarithm is at most $2/(C+1)$. The binomial inverse-count identity proves the first bound. For the second apply Jensen separately to the two log terms. For an exit,
$p(h+1+\lambda)\E[1/(C+\lambda)]\le(1+\lambda/(h+1))/\lambda$
because $C+\lambda\ge\lambda(C+1)$. For a stay,
$(1-p)(h+1+\lambda)\E[1/(h-C+1)]\le1+\lambda/(h+1)$.
Use $\log(1+x)\le x$ in the stay term. Endpoints $p=0,1$ follow by continuity.
\end{proof}

Set $J=\log(e/\lambda)$. On a good pilot, Lemma~\ref{lem:virtual} bounds the expected contribution from meeting the quota by the first binomial bound with denominator $\gtrsim1+N\pi_i$. On a bad pilot, use the second bound uniformly in the virtual $h$. Use it at $h=0$ for a failed quota. This gives the risk bound
\[
 C\sum_{\pi_i>0}\left[\frac{\pi_i J}{1+N\pi_i}
   +(p_iJ+\lambda)\min\{\pi_i,1/E_s\}\right].
\]
Indeed the two failure probabilities are bounded by Lemma~\ref{lem:visits} with $E_s$. Since $p_i\le s\le2$ and $\lambda\le\max(1/T,\min(s,1))$ for a full-support chain in $\Mcal_2(\gamma)$, both $p_i/E_s$ and $\lambda/E_s$ are $O(1/N)$. If $s=0$ with full support, $\gamma=0$ necessarily. If $\pi$ is a point mass, the occupied row has deterministic counts in both blocks and its stay loss is at most $\lambda/(1+h)\lesssim1/N$. This proves the upper bound in \eqref{eq:bin}.

\subsection{A common training record and two different exit probabilities}\label{sec:twopoint}

The iid binary subfamily yields a lower bound $c/N$ for every $\gamma$ in scope. The panel and the test state together supply $m(T+1)+1\le3N$ iid draws from the Bernoulli parameter, so Lemma~\ref{lem:iid} applies.

For the logarithmic term, specialize Section~\ref{sec:price} to $U=0$, so
$v=\lambda$. For later use, if two binary kernels share $a$ and have
respective exits $b_j>0$ from state one, the equal-prior joint masses
of hypothesis $j$ and the record $Z$ (all training states zero, query one) are
\begin{equation}\label{eq:weights}
 w_j=\tfrac12\,\frac{a}{a+b_j}
             \left(\frac{b_j}{a+b_j}\right)^m(1-a)^N .
\end{equation}
At $a=1/(8N)$, $b_0=\max\{\gamma,1/(8T)\}$, $b_1=1/2$,
the posterior calculation in Section~\ref{sec:price} yields the
$\log(1/\lambda)/N$ lower bound for small $\lambda$. The iid bound above
covers the remaining values.

\subsection{Proof of Theorem~\ref{thm:adapt}}
\begin{proof}
For the upper bounds replace the smoothing parameter in the quota rule by $\eta=u/T$ and put $J_\eta=\log(e/\eta)$. Lemma~\ref{lem:binrow} and the pilot argument in Appendix~\ref{sec:pathupper} apply at any $0<\eta\le1$. On a full-support binary chain, they give
\[
 L(P,\pi,\hat P)\le C\left[\frac{J_\eta}{N}+
          \sum_i(p_i J_\eta+\eta)\min\{\pi_i,1/E_s\}\right].
\]
Since $p_i/E_s\le2/N$ and $E_s\ge m$, this gives $NL_0\lesssim J_\eta+T\eta\lesssim u$. On $\Mcal_2(1/2)$ we have $E_s\ge N/2$ for full support, giving $NL_{1/2}\lesssim J_\eta$. A point-mass stationary law gives a deterministic occupied row and the same bounds, including the separate $m=T=1$ rule.

For the converse, take the slow chain with $a=1/(8N)$ and $b=1/(8T)$. On the all-zero training panel with query one, the rule outputs some exit forecast $q$ (its mean over internal randomness suffices by convexity). This event has probability at least $c/m$ by \eqref{eq:weights}. Hence $D(\Ber(b)\Vert\Ber(q))\le C A u/T$. This divergence is at least $(1-b)q-\hbin(b)$, and $\hbin(b)\le C\log(eT)/T$. It follows that $q\le K(1+A)u/T$ for a universal $K$. Now take a memoryless source with probability $a$ of symbol one. The probability of the same observation is exactly $a(1-a)^{N+m}\ge 3/(32N)$, since $N+m\le2N$. The true exit probability is $1-a$. Thus $N L_{\mathrm{iid}}$ is at least a universal positive constant times
\[
 (1-a)\log(1/q)-\hbin(a)
 \ \ge\ (7/8)\log(T/u)-C_A,
\]
with an additive constant depending only on $A$. The iid Bernoulli minimax lower bound gives $N L_{\mathrm{iid}}\ge c$ for every rule, including bounded $T/u$. Combining both bounds proves the converse. When the source is known to be memoryless, add-one smoothing on the pooled independent symbols gives the matching $O(1/N)$ risk.
\end{proof}

\section{Proofs with independent state observations}\label{sec:snapshots}

\subsection{Risk of the snapshot-dependent estimator}

For $U\ge1$ use \eqref{eq:forecast} with $n_u=\min(U,N)$, $r=N/n_u$
and $D_i=r(1+K_i)$, where $K_i$ counts row $i$ among the first $n_u$
snapshots. The uniform rule at $m=T=1$ has risk at most $\log 2$. Assume
$mT>1$ below.

Fix a row with exit probability $p$ and write $D=D_i$. In a virtual sample of $h$ iid labels let $C\sim\mathrm{Bin}(h,p)$. For fixed $D,h$, its expected row loss $r_h$ has the two bounds
\begin{align}
 r_h&\le\frac{3+\log(1+D/(h+1))}{h+1},\label{eq:snaprow1}\\
 r_h&\le C_0p[1+\log(1+pD)]+\frac{1}{h+1+D}.\label{eq:snaprow2}
\end{align}
The first is Lemma~\ref{lem:binrow}. For the second, with $\eta=\eta_i(h)$, separate $C=0$ from $C\ge1$ to obtain
\[
 \E\frac{1}{C+\eta}\le\frac{(1-p)^h}{\eta}
                      +2\E\frac{1}{C+1}.
\]
The binomial inverse-count identity and $p(h+1)(1-p)^h\le1$ give
$p(h+1+\eta)\E[1/(C+\eta)]\le C_1(1+pD)$.
Jensen's inequality bounds the exit part of the expected KL by $p\log[C_1(1+pD)]$. For the stay part use $(1-p)\E[1/(h-C+1)]\le1/(h+1)$, giving an upper bound $\eta/(h+1)=1/(h+1+D)$. Endpoint values follow by continuity.

To bound the loss on a bad pilot or a missed quota, we use an exponential bound for the visit count. Write $s=P_{01}+P_{10}$, $t=\min(s,1)$, and $x=N\pi_i p$. With both stationary masses positive, $\pi_0P_{01}=\pi_1P_{10}$ proves reversibility. The nonconstant eigenvalue is $1-s$. For $s>0$ the stationary Bernstein moment bound of \citet[Theorem~2, eq.~(7)]{bernmarkov} applied to $f=\pm(\one_{\{i\}}-\pi_i)$ gives
\[
 \log \E_\pi\exp\!\left(z\sum_{j=1}^{\ell} f(X_j)\right)
       \le C\ell\pi_i z^2/t,\qquad 0\le z\le c t .
\]
Indeed its clipped right eigenvalue is $1-t$, $|f|\le1$ and $\pi(f^2)\le\pi_i$. Multiply moment bounds across independent paths in a block. With $z$ a sufficiently small fixed multiple of $t$, a deviation by half the expected count $K\pi_i$ in a block of total length $K\ge N/3$ has probability at most $2\exp(-c' N\pi_i t)$. For $T=1$ the block consists of independent states and ordinary Bernstein gives the same bound. When $s=0$, both exit probabilities vanish and the bound $1$ suffices. Since $p\le t$ for either binary row, the bad-pilot probability and the missed-quota probability are each at most $C\exp(-c x)$ by the quota inequalities of Lemma~\ref{lem:visits}.

On a good pilot, drop the success indicator by Lemma~\ref{lem:virtual} and use \eqref{eq:snaprow1}, with $h+1\gtrsim 1+N\pi_i$. Since $\E D=r+N\pi_i$, Jensen's inequality bounds its stationary-weighted contribution by $C\log(er)/N$. On a bad pilot use \eqref{eq:snaprow2} uniformly in the virtual $h$ and at $h=0$ for a missed quota. The extra counts are independent of these events. Also
\[
 \pi_i\E[1/D]\le \frac{\pi_i}{r}\,\frac{1}{(n_u+1)\pi_i}\le\frac1N,\qquad
 \E\log(1+pD)\le\log(1+r+x).
\]
Thus the weighted contributions are at most
$C[1+x e^{-cx}\{1+\log(1+r+x)\}]/N\lesssim \log(er)/N$.
If $\pi$ is a point mass, the occupied row always stays and fills its deterministic quota $h$ with $h+1\gtrsim1+N$, giving loss at most $1/(h+1+D_i)$. This proves the asserted marginal-sample upper bound. When the actual $\pi$ is supplied, the deterministic choice $D_i=1+N\pi_i$ gives the same proof with $r=1$.

Appendix~\ref{sec:pathupper} independently bounds the trajectory-only rule by $C\log(e/\lambda)/N$. Choose whichever of the two upper bounds is smaller using only $m,T,U,\gamma$. Since $\max\{m,U\}\le m+U\le2\max\{m,U\}$, the smaller bound is within a universal constant of \eqref{eq:snapbin}, including $U=0$.

\subsection{Upper bounds for Corollary~\ref{cor:snapadapt}}

\begin{proof}
When $U\ge m$, replace $D_i$ by $(r/u)(1+K_i)$, with $r=N/U\in[R,2R]$. Equation~\eqref{eq:snaprow1} on the good pilot costs at most $C\log(er/u)/N$ per row, since $\E D_i=r/u+N\pi_i/u$. The exit term of \eqref{eq:snaprow2} on the bad events also has the same bound, as its product with $N$ is at most $Cxe^{-cx}[1+\log(1+r/u+x)]$. The inverse-scale term costs at most $\pi_i\E[1/D_i]\le u/N$. On the class with gap at least $1/2$ its contribution is at most $C\pi_i e^{-cN\pi_i}\le C'/N$ because $D_i\ge1$ and the occupancy bound there has $t\ge1/2$. The point-mass case uses its deterministic quota. Since $\log(er/u)\lesssim u$, both upper bounds follow. If $U<m$, then $N/(m+U)>T/2$ and $R\le T<2R$. Ignore the extra data and take $\eta=u/T\le1$ in the upper-bound proof of Theorem~\ref{thm:adapt}. The estimate preceding its final choice of $u$ gives $NL_0\lesssim T\eta+\log(e/\eta)$ and $NL_{1/2}\lesssim\log(e/\eta)$. Here
\[
 \log(eT/u)\le\log(2eR/u)\le(1+\log 2)\log(eR/u).
\]
As $u\ge\log(eR)$ and $u\le R$, these bounds apply even when $u<\log(eT)$.

\end{proof}

\subsection{Lifting the fixed-marginal priors}\label{sec:fixed-margins}

To fill any unused states, split one active state into a fixed number of copies. Upon each visit assign a copy independently with fixed positive probabilities, also at a stationary start. The refined stationary distribution is known, and the lifted transition averages a test function within each group of copies before applying the old kernel. Conditional expectation is an $L^2$ contraction, so the required gap is preserved. An observer of the original chain can simulate all copy labels, including that of the query. Grouping the forecast back into the original states cannot increase KL. For irreducibility in the row construction approximate $H$ by $(1-\xi)H+\xi J_d$ with $(J_d)_{ij}=1/d$, preserving its fixed marginals. The finite-prior continuity argument of Section~\ref{sec:matching} applies, and the same argument applies to the coverage priors with fixed $\pi$.

\section{Lower bounds inherited from continuation prediction}\label{app:han}

\citet{han} evaluate a transition at the terminal state of the training path. The double-logarithmic cost of binary continuation was established by \citet{fops}. Two of the priors in \citet{han} yield trajectory-only lower bounds here after the row is queried independently.

\subsection{An unseen pair of states}

In the three-state construction of Section~\ref{sec:three}, give the two rare
states total mass $w$. The hidden bit is unknown exactly when all $m$ paths
start in the common state. Its Bayes risk, in nats, is
\[
 w(1-w)^m\log 2
  = \frac{\log 2}{m+1}\left(\frac{m}{m+1}\right)^m
  \qquad\text{at }w=1/(m+1).
\]
With one path this costs a quarter of a bit at every training length. This example is a boundary specialization of the hidden-block construction of \citet[eq.~(42)]{han}. Set $k=3$, write their bridge probability as $\varepsilon$, and choose their two-state symmetric subkernel to be the identity or the swap. The stationary law is $(1/2,1/4,1/4)$. The probability that training stays in the common state for $T$ transitions and a fresh query lies in the pair is $(1-\varepsilon)^T/4$. On that event the bit is still fair and the next output reveals it with probability $1-\varepsilon$. The event contributes $(1-\varepsilon)^{T+1}\log 2/4$ to Bayes risk. Letting $\varepsilon\downarrow0$ proves the same lower bound over irreducible, aperiodic chains. For odd $k\ge5$, choosing the hidden subkernel as a uniform perfect matching gives a uniform partner among $k-2$ states on the same event. Its contribution in nats is $(1-\varepsilon)^{T+1}\log(k-2)/4$. Together with the uniform predictor this recovers the single-path unrestricted order $\log k$ directly. An unused state embeds the preceding odd alphabet into each even alphabet, with $k=4$ covered by the three-state example.

\subsection{The binary logarithmic lower bound}

The same logarithmic lower rate follows using two kernels already present in \citet[eq.~(60)]{han}. For small $\lambda$, set $n=N$, $g=\sqrt{\lambda}$, $L=\log(1/g)$ and take the index scale $\beta=L/(5\log L)+O(1)$ in their journal equation~(59). The index set in their equation~(60) contains $j=\lceil2\beta\rceil$ and $2j$ for large $L$. Up to relabeling the states, choose its common exit probability $a=1/N$ and its respective other exits $b_f=L^{-j}$ and $b_s=L^{-2j}$. Their ratio satisfies $\log(b_f/b_s)=j\log L\asymp\log(1/\lambda)$. Also $-\log b_s=(4/5)L+O(\log L)$, so $b_s\ge\lambda$ and both kernels have gap at least $\gamma$. Give the two kernels equal prior weight and use our independent-query event $Z$. In \eqref{eq:weights}, $ma/b_s\le1$ and $(1-a)^N\ge1/4$, which give $w_t\asymp a/b_t$ for $t\in\{s,f\}$. The posterior exit on $Z$ is at most $C b_s$. Since $D(\Ber(p)\Vert\Ber(q))\ge p[\log(p/q)-1]$, the larger-exit member contributes at least $cN^{-1}[\log(b_f/b_s)-O(1)]$. The iid lower bound handles the remaining $\lambda$.

\section{Learned coding and independent test words}\label{app:coding}

\subsection{Binary frozen coding in the conference and preprint versions}\label{sec:comparison}

In Section~III of \citet{hostisit}, equation~(28) defines the worst expected stationary-weighted row KL in bits and (29) defines its tail probability. These are equations~(37) and~(38) of \citet{host}. In both versions $p_i$ denotes the probability of staying in state $i$. The stationary weights printed at the start of the section are inconsistent with that convention. For exits $a=1-p_0$ and $b=1-p_1$ with $a+b>0$, the weights are $(b,a)/(a+b)$. The conference text refers to the preprint for the proofs.

Published Proposition~1 (preprint Proposition~2) gives a single-path lower bound of half a bit. Its preprint argument forecasts an unseen row with probability $1/2$. Stationarity couples the exit probability of that row to the probability of the training record and the test query. The asymmetric forecast of Section~\ref{sec:binary} exploits this constraint even when the row is unobserved.

For a finite comparison, take $m=1$, even $T$, $\lambda=1/T$, $K=T/2$ and $u=\min(s,1)$. Put $V=\min(K,2/u)$ with $2/0=\infty$. For each row of positive mass, the variance calculation in Section~\ref{sec:binary} gives $\Var(S_i),\Var(F_i)\le K\pi_i V$. Each of $\Prob(G_i^c)$ and $\Prob(F_i<K\pi_i/2)$ is at most $4V/(K\pi_i)$. On $G_i$, $h_i+1\ge K\pi_i/8$. The good-pilot virtual row therefore contributes at most $8(3+\log T)/K$ after weighting. The bad-pilot virtual row and the failed-quota fallback together contribute at most $12V\{p_i\log(2T)+1/T\}/K$, since failure is contained in $G_i^c\cup\{F_i<K\pi_i/2\}$. Now $Vp_i\le2$ and $V/T\le1/2$. Summing over both rows gives the following explicit bound in nats, including point-mass stationary laws, of
\[
 \sup_{\Mcal_2(0)} L\ \le\ \frac{120+96\log 2+128\log T}{T}
 \ \le\ \frac{200+128\log T}{T}.
\]
At $T=8192$ this is less than a quarter of a bit, contradicting the stated half-bit lower bound.

With both sample dimensions tending to infinity, conference Theorem~2, equation~(30), and preprint Theorem~3, equation~(43), claim leading risk $2\alpha_0/(M\ln 2)$ bits for the symmetric add-constant estimator. Here $M=m(T+1)$ is the total number of training symbols. The companion lower bounds in conference (31) and preprint (44) give $1/(M\ln 2)+o(1/M)$. A lower bound of that size is compatible with \eqref{eq:bin}. To see the boundary issue directly, take $m=T\to\infty$ and use just the first chain in Section~\ref{sec:twopoint}, with $a=1/(8mT)$ and $b_0=1/(8T)$. Its state~1 has mass $1/(m+1)$. By \eqref{eq:weights} the probability of an all-zero panel together with query~1 is $2w_0\asymp1/m$. Any symmetric add-constant estimate, including equation~(39) of \citet{host} applied to the observed counts, assigns exit probability $1/2$ there. Its excess risk on this event alone is at least
\[
 2w_0\{\log 2-\hbin(1/(8T))\}\ \gtrsim\ 1/m .
\]
The argument before Proposition~2 of \citet{host} discards a row when its limiting stationary weight vanishes. A vanishing weight of order $1/m$ is still much larger than $1/(mT)$. For any forecast on this record, the pair used in Appendix~\ref{sec:twopoint} forces a risk of order at least $\log(T)/(mT)$ for one of the two chains.

\subsection{Fixed-start finite-state machines}

\citet[Section~III]{allerton} give a mean weighted KL in (25) and a tail criterion in (26). All words begin in a specified state. A machine with an extra initial state can emit $X_0\sim\pi$ and then enter the emitted state, reproducing the stationary Markov data exactly. Each test word of length $T+1$ then has expected transition loss $T L$ for a frozen predictor. The extra state's occupation fraction is $1/(T+1)$ and it is visited $m$ times in training. With $m=T\to\infty$, its fraction tends to zero while its total visit count diverges. Theorem~6, equation~(27), assumes occupation fractions bounded below. Equation~(34) treats finite limiting expected visit counts. The following example addresses the Poisson comparison used in deriving the latter equation.

For their fixed-start model, take a common state which emits one and moves to an absorbing state with probability $p$, or emits zero and stays otherwise. The absorbing state can always emit zero. In $n$ words of length $s$ started at the common state, let $V$ count the emission times spent in the absorbing state. For fixed $c>0$ take $p=2c/[ns(s-1)]$ and let $n,s\to\infty$. Directly,
\[
 \E V=n\sum_{t=0}^{s-1}[1-(1-p)^t]\longrightarrow c,\qquad
 \Prob(V=0)=(1-p)^{n(s-1)}\longrightarrow1 .
\]
The first limit follows by expanding uniformly for $sp\to0$, with total error $O(np^2s^3)$. Thus a limit of $c$ expected visits permits more zero-visit probability than the Poisson value $e^{-c}$ used as an extremal model on that page. The occupation bound in their Theorem~6 excludes this example.

\subsection{The binary batch prediction theorems of Bondaschi and Gastpar}\label{app:batch}

We use the October 2026 expansion \citep[version~1, Section~IX]{batch}. Write $n$ for its number of training words and $\ell$ for their length in symbols. Equation~(111) restricts the two exit probabilities $(p,q)$ to $[\delta,1-\delta]^2$ for fixed $0<\delta<1/2$. Equations~(112)--(114) distinguish a known initial law, a stationary initial law determined by the kernel, and an unknown free initial law. Each word is independently initialized.

The predictor in (130) fits one transition matrix to the training data and then holds it fixed throughout an independent test word. For the stationary-start class in (113), the transition regret in (118) has the exact identity
\[
 R^{(P)}_{n,\ell}(\hat P,\theta)
 =\sum_{t=1}^{\ell-1}\sum_i\pi_i\,\E_{\mathcal D}D(P_i\Vert\hat P_i)
 =(\ell-1)L(P,\pi,\hat P).
\]
Independence of the test word and stationarity justify the second expression at every time. Their Theorem~14, (131)--(132), gives a transition-regret upper bound with leading term $1/n$ as $n,\ell\to\infty$ jointly. For $n=m$ and $\ell=T+1$ this yields the interior one-step rate with leading term $1/N$. Their Appendix~H, (354)--(357), uses a contraction factor bounded by $1-2\delta$ in the visit-count concentration argument. The constants depend on $\delta$.

Their Theorem~16, (135)--(137), concerns minimax regret for the entire test word, including its first symbol. The leading terms for known, stationary, and free initial law are respectively $1/n$, $1/n$, and $3/(2n)$. Its lower bound uses the conditional mutual information in Lemma~15. Their Appendix~I completes the argument with priors supported on a compact subrectangle of $\Theta_\delta$. A known initial law in (112) is fixed independently of the kernel. The stationary model (113) ties it to the kernel without revealing its value. Our boundary choice $a=1/(8mT)$ eventually violates (111) for every fixed $\delta>0$. Neither batch theorem supplies $U$ independent observations of the invariant law.

\section{Related risk criteria}\label{app:criteria}

\citet{li} bound stationary-weighted KL for rank-constrained matrices. \citet{zhu} allow zero entries and assume the nonzero entries lie between $\alpha/k$ and $\beta/k$ for fixed positive constants. \citet{yuksel} study out-of-sample conditional KL after training on independent sequences. Their equation~(6) specializes to our population criterion on a stationary first-order chain, conditional on training. Their bounds assume bounded logits. \citet{paths} and \citet{wolfer} distinguish reaching a row from learning it, with maximum-row guarantees involving minimum stationary mass. A total-variation guarantee permits a forecast to assign zero mass to a positive-probability outcome, which gives infinite KL.

\citet{tu} study squared prediction error on fresh trajectories under a small-ball condition on excitation. In our experiment an indicator of a rare state can vanish throughout a trajectory with positive probability. \citet{foo} estimate a conditional distribution from iid context--label pairs. \citet[Theorem~1]{balance} use known marginals to reduce variance when estimating a linear functional of an iid joint law. Section~\ref{sec:mainrow} instead scores an entire conditional distribution. The iid multinomial component of our bounds is classical \citep{paninski,kamath}. Here future context counts can depend on earlier labels, which is why the quota argument in Lemma~\ref{lem:virtual} uses a virtual sample.

\subsection{Constrained risk and universal sequential coding}

In the natural specialization of the general-loss inequality of \citet[Theorem~2]{duchi}, take $m=1$, $a=b=1/(8T)$ in the slow chain, and take the iid source with rare probability $a$ as the alternative. Each word with one isolated interior one contributes $2(1-a)^{T+2}$ to the full-training-data $\chi^2$ affinity $\sum_z P_{\mathrm{iid}}(z)^2/P_{\mathrm{slow}}(z)$. There are $T-1$ such words. The loss separation in that theorem is at most $aD(\Ber(1-a)\Vert\Ber(a))=O(\log T/T)$, by using the slow chain's true kernel as the common action. With allowed slow risk $A\log(eT)/T$ the positive-part bound is zero for all sufficiently large $T$. Conditioning on a shared observation in our proof retains the relevant logarithmic loss.

Theorem~2 of \citet{ctw} adapts to unknown memory order through cumulative redundancy. To test the information content of a cumulative guarantee, at one designated time mix any sequential code's forecast with $\delta_0$ with weight $3/4$, using the original code on all other data histories and times. Cumulative regret on every word increases by at most $\log 4$. Yet under fair iid data the one-step excess loss at the designated time is at least $D(\Ber(1/2)\Vert\Ber(1/4))=(\log(4/3))/2$. A cumulative redundancy bound therefore allows constant loss at a specified time.

\section{Computing the Bayes risks in Figure~\ref{fig:allocation}}\label{app:figure}

For the binary panel, fix $U$ and use the two equally likely kernels
$P^{(j)}$ from the caption, with stationary laws $\pi^{(j)}$ and rare-state
probabilities $p_j=\pi^{(j)}_1=a/(a+b_j)$. Group each training word by
its initial state $s$ and four transition counts $n_{xy}$. All words in
a group $g$ have the same likelihood under either kernel. The number of
runs of symbol $x$ is $r_x=\mathbf1_{\{s=x\}}+n_{1-x,x}$, and its total
number of occurrences is $\ell_x=r_x+n_{xx}$. The initial state fixes
the order of the alternating runs. For a feasible group, splitting
$\ell_x$ occurrences into $r_x$ positive run lengths gives its multiplicity
\[
 M(g)=\prod_{x=0}^1 C(\ell_x,r_x),\qquad
 C(\ell,r)=\binom{\ell-1}{r-1}\quad(1\le r\le\ell),\qquad C(0,0)=1 .
\]
At $T=256$ the $2^{257}$
training words form only $65{,}794$ nonempty groups.

Let $d$ be the number of ones among the $U$ independent snapshots.
At query 0 both kernels have the same exit probability, giving zero
Bayes loss. At query 1, the joint weight of hypothesis $j$, group $g$,
snapshot count $d$ and the query is
\[
 W_j(g,d)=\tfrac12 M(g)\,\pi^{(j)}_s
 \prod_{x,y=0}^1(P^{(j)}_{xy})^{n_{xy}}
 \binom Ud p_j^{\,d}(1-p_j)^{U-d}\,p_j .
\]
The final factor accounts for the query itself. For each $(g,d)$ the
posterior exit is $q_{gd}=(W_0b_0+W_1b_1)/(W_0+W_1)$. The left ordinate is
\[
 N\sum_g\sum_{d=0}^U\sum_{j=0}^1 W_j(g,d)\,
 D\bigl(\Ber(b_j)\Vert\Ber(q_{gd})\bigr).
\]
The script evaluates this finite sum using log weights and floating-point
arithmetic. It checks the result by enumerating individual binary words
and ordered snapshots for $1\le T\le6$ and $0\le U\le T$.

In the right panel, any path starting in the rare pair reveals the hidden
bit on its first transition. The bit remains fair if all $m$ starts are
common, an event of probability $(1-w)^m$. An independent query is rare
with probability $w$ and then costs $\log 2$. Their product gives the
unscaled Bayes risk plotted at that $m$ (Appendix~\ref{app:han}).
The source package includes \texttt{plot\_data\_allocation.py} for both panels.

\end{document}